\documentclass[11pt,letterpaper]{article}

\usepackage{iftex}
\ifPDFTeX\usepackage[utf8]{inputenc}\fi
\usepackage[T1]{fontenc}
\usepackage[english]{babel}
\usepackage[left=0.76in,right=0.76in,top=0.68in,bottom=0.66in,footskip=0.35in]{geometry}
\usepackage{amsmath}
\usepackage{mathpazo}
\usepackage{microtype}
\usepackage{graphicx}
\usepackage{array,booktabs,caption}
\usepackage{xcolor}
\usepackage[numbers,sort&compress]{natbib}
\usepackage{placeins,float}
\usepackage{hyperref}
\usepackage{xurl}
\usepackage{doi}

\definecolor{paperlink}{HTML}{163477}
\hypersetup{colorlinks,linkcolor=paperlink,citecolor=paperlink,urlcolor=paperlink}
\newcolumntype{L}[1]{>{\raggedright\arraybackslash}p{#1}}
\newcolumntype{C}[1]{>{\centering\arraybackslash}p{#1}}
\newlength{\manuscripttablewidth}
\title{Subsurface Model Programming: How a Language Model Relates Reservoir Heterogeneity to Well Responses}
\author{Yanchen Song}
\date{}
\renewenvironment{abstract}
  {\par{\centering\large\bfseries\abstractname\par}\small}
  {\par}
\hypersetup{pdftitle={Subsurface Model Programming: How a Language Model Relates Reservoir Heterogeneity to Well Responses},pdfauthor={Yanchen Song}}
\makeatletter
\newcommand{\ClosingSectionSpacing}{%
  \setlength{\parskip}{4pt plus 1pt minus 1pt}%
  \renewcommand{\section}{\@startsection{section}{1}{\z@}%
    {-2.7ex \@plus -.8ex \@minus -.2ex}{1.5ex \@plus .2ex}{\normalfont\Large\bfseries}}%
  \renewcommand{\subsection}{\@startsection{subsection}{2}{\z@}%
    {-2.25ex \@plus -.7ex \@minus -.2ex}{1.2ex \@plus .2ex}{\normalfont\large\bfseries}}%
}
\makeatother

\begin{document}
\begingroup
\centering
{\fontsize{23}{27}\selectfont\bfseries Subsurface Model Programming:\par}
\vspace{4pt}
{\fontsize{17.5}{21}\selectfont\bfseries
How a Language Model Relates\\
Reservoir Heterogeneity to Well Responses\par}
\vspace{11pt}
{\large Yanchen Song\textsuperscript{*}\par}
\vspace{6pt}
{Research Institute of Petroleum Exploration \& Development\\
China National Petroleum Corporation, Beijing 100083, China\par}
\vspace{4pt}
{\small\url{https://github.com/syclong/llm-reservoir-physics}\par}
\endgroup

\begingroup
\renewcommand{\thefootnote}{\fnsymbol{footnote}}
\footnotetext[1]{Corresponding author: Yanchen Song (\href{mailto:sycindex@gmail.com}{sycindex@gmail.com}).}
\endgroup
\vspace{11pt}
\begin{abstract}
\noindent Large language models (LLMs) can directly read and edit reservoir simulation decks in \emph{Subsurface Model Programming}, yet a reasonable edit alone does not prove that a model understands flow physics rather than relying on surface shortcuts. On a heterogeneous SPE10 waterflood benchmark, we test a compact open-weight LLM (Qwen4-35B-A3B, 3B active parameters) without simulator feedback using OPM Flow verification, Jacobian lens readouts, and hidden-state swaps. First, when free to edit anywhere, the model leaves an already-matched reservoir unchanged and pinpoints the dominant injector-to-producer flow corridor, ranking in the top 5\%--7\% of all candidate locations across the field for improving well fit. Second, when applying the same permeability increase to either the high-permeability direct path or an adjacent low-permeability row, it picks opposite rows for early versus late breakthrough; internal readouts show invariant permeability rankings paired with target judgments that flip across tasks to drive opposite choices. Third, when pressure and water-cut targets vary separately at the same location, the model internally separates pressure from water-cut cues and maps them onto permeability versus porosity edits before writing the scaling factor; with the input prompt and generated reasoning text fixed, replacing the hidden state with that from a run proposing the opposite permeability change reverses whether the model increases or decreases permeability in 7/16 trials versus 0/48 random controls. Together, these results show that a compact open-weight LLM separates geological understanding from production demands and combines them to drive reservoir edits, providing a mechanistic basis for history matching, development design, and physics-consistent post-training.

\smallskip
\noindent\textbf{Key words:} Subsurface Model Programming; reservoir heterogeneity; well responses; open-weight language models; internal representations; causal intervention
\end{abstract}

\nocite{Song2026Deck,Izgec2010,Moyner2015,Oliver2011,Song2026Physics,Buehler2026,Gurnee2026,Wang2026,Bogdan2025,Geiger2021,Christie2001,Rasmussen2021}

\section{Introduction}
\begingroup\setlength{\parskip}{3pt}\linespread{0.965}\selectfont

Large language models (LLMs) are increasingly used to read technical documents, write executable code, and assist engineering decisions. In reservoir engineering, this extends to \emph{Subsurface Model Programming}, where an LLM directly reads and edits numerical simulation decks to assess interwell connectivity, revise reservoir models, and propose development plans~\citep{Song2026Deck}. Yet a reasonable proposal alone does not prove that the model represents or uses the underlying flow physics. It could reflect genuine spatial reasoning, or it could come from memorized patterns, lexical cues, or numerical shortcuts. Telling these possibilities apart matters for reliability, error diagnosis, and physics-based workflows.

In heterogeneous reservoirs, linking subsurface properties to well behavior is inherently coupled and spatiotemporal. Pressures, rates, water cut, and breakthrough timing all reflect multiphase flow distributed across competing pathways~\citep{Izgec2010,Moyner2015}. History matching provides a controlled setting for studying this relationship, as proposed property edits can be tested directly against observed well responses.

Evaluating a subsurface decision therefore involves two distinct judgments: how a local alteration affects fluid flow, and what response is desired at the wells. Because different property adjustments can shift a well response in the same direction~\citep{Oliver2011}, sound decision-making requires integrating both judgments rather than applying a fixed heuristic.

Recent interpretability work shows that language models can encode physical relationships even when those quantities are never written in the prompt. Song et al.~\citep{Song2026Physics} gave a model only the motion histories of coupled masses, without energy values, yet found internal signals tracking system energy that linked to later forecasts. In materials science, Buehler~\citep{Buehler2026} reversed input changes across matched questions and showed that hidden-state shifts distinguished positive from negative physical laws, while targeted interventions shifted answers according to the physical context.

To inspect how these judgments are represented inside the model, we use the Jacobian lens (J-lens)~\citep{Gurnee2026}, which maps an intermediate hidden state directly to vocabulary scores. Following the token-by-token alignment of VERITAS~\citep{Wang2026}, we compare the scores for \emph{higher} and \emph{lower} at two places in the generated text: after the model mentions a candidate region, and after it mentions the target response. When geology is fixed and the target changes, comparing these two sites tests whether the relative evaluation of the regions changes with the chosen location or remains distinct from it.

However, readability alone does not establish causal use. Prior studies evaluate causal influence by replacing intermediate reasoning steps~\citep{Bogdan2025} or exchanging hidden states between matched examples~\citep{Geiger2021}. Here we exchange internal states between runs that propose opposite edit directions after the model has specified the grid cells and rock property, but before it writes the numerical multiplier, to test whether those states alter the direction of the proposed edit.

We evaluate Qwen4-35B-A3B, an open-weight model, on a 13 \ensuremath{\times} 9 single-layer sector from SPE10~\citep{Christie2001}. Provided solely with a text-based simulation deck and well observations, the model submits one proposed edit per task without simulator feedback on candidate edits; each proposal is subsequently evaluated with OPM Flow~\citep{Rasmussen2021}. As summarized in Fig.~\ref{fig1}A, the study links three experiments. The first allows unconstrained selection of the edited region and compares the selected zone against all 99 comparable windows across the sector (Fig.~\ref{fig1}B). The second fixes the edit magnitude and alters the target response to examine both row selection and internal readouts (Fig.~\ref{fig1}C). The third varies pressure and water-cut targets independently at a fixed location and exchanges hidden states prior to generating the numerical multiplier (Fig.~\ref{fig1}D).

\begin{figure}[H]
\centering
\includegraphics[width=.90\linewidth]{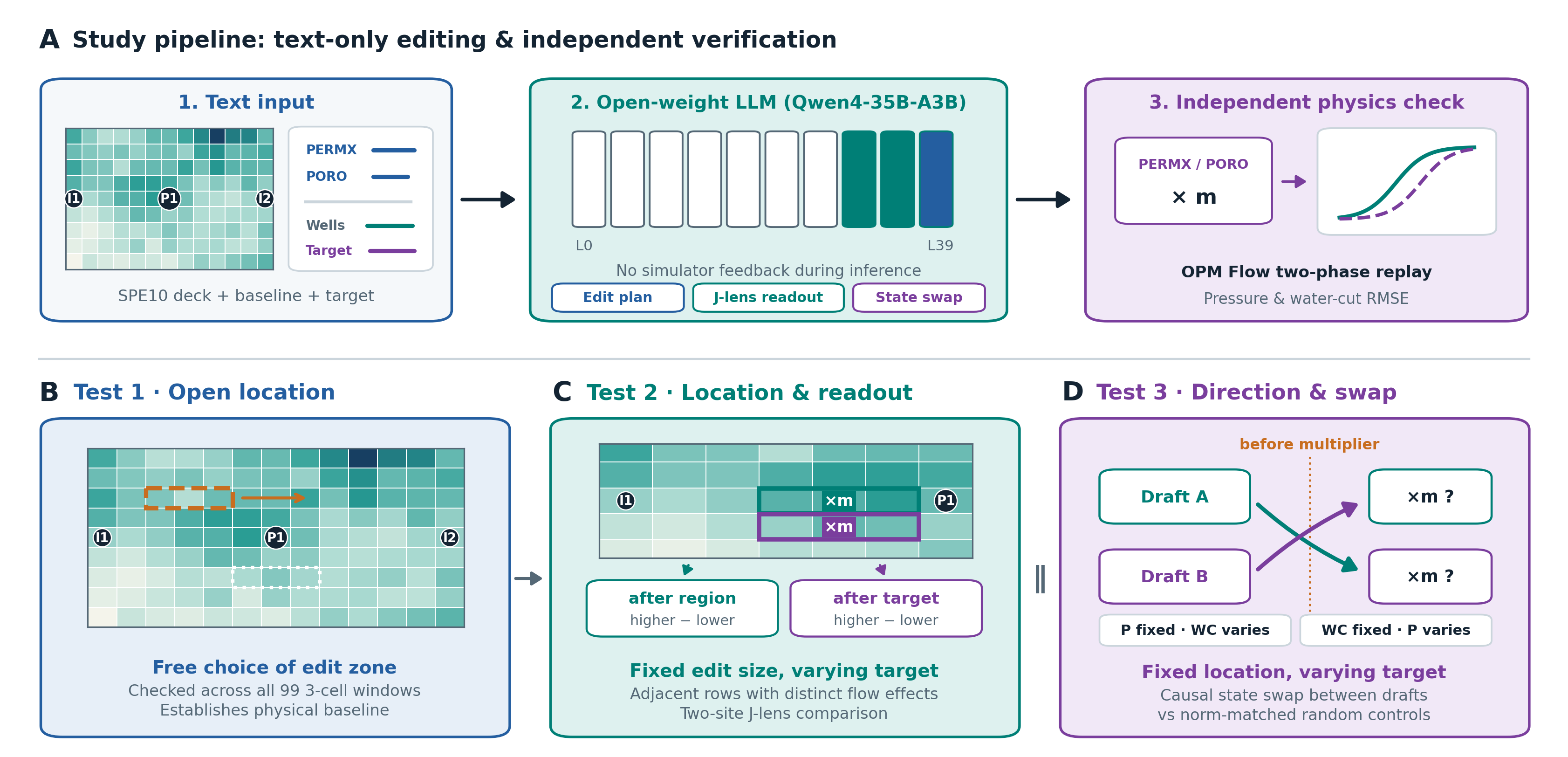}
\caption{Overview of the study pipeline and three linked tests. (A) Text-only reservoir editing workflow: the open-weight LLM receives the SPE10 deck, baseline simulation output, and target well data with no simulator feedback; proposed edits are checked independently with OPM Flow while reasoning traces, J-lens readouts, and state swaps are analyzed. (B) Test 1 checks unconstrained location choices against all 99 comparable three-cell windows. (C) Test 2 fixes the edit magnitude across adjacent rows under contrasting target responses and reads higher versus lower after region and target mentions. (D) Test 3 varies pressure and water-cut targets separately at a fixed location and swaps hidden states before the multiplier is written. Conceptual structure adapted from refs.~\citep{Buehler2026,Gurnee2026,Wang2026,Bogdan2025,Geiger2021}.}
\label{fig1}
\end{figure}

\par\endgroup
\section{Methods}

\subsection{\texorpdfstring{\raggedright}{}Reservoir model, target well histories, and experimental design}

\begin{figure}[H]
\centering
\includegraphics[width=\linewidth]{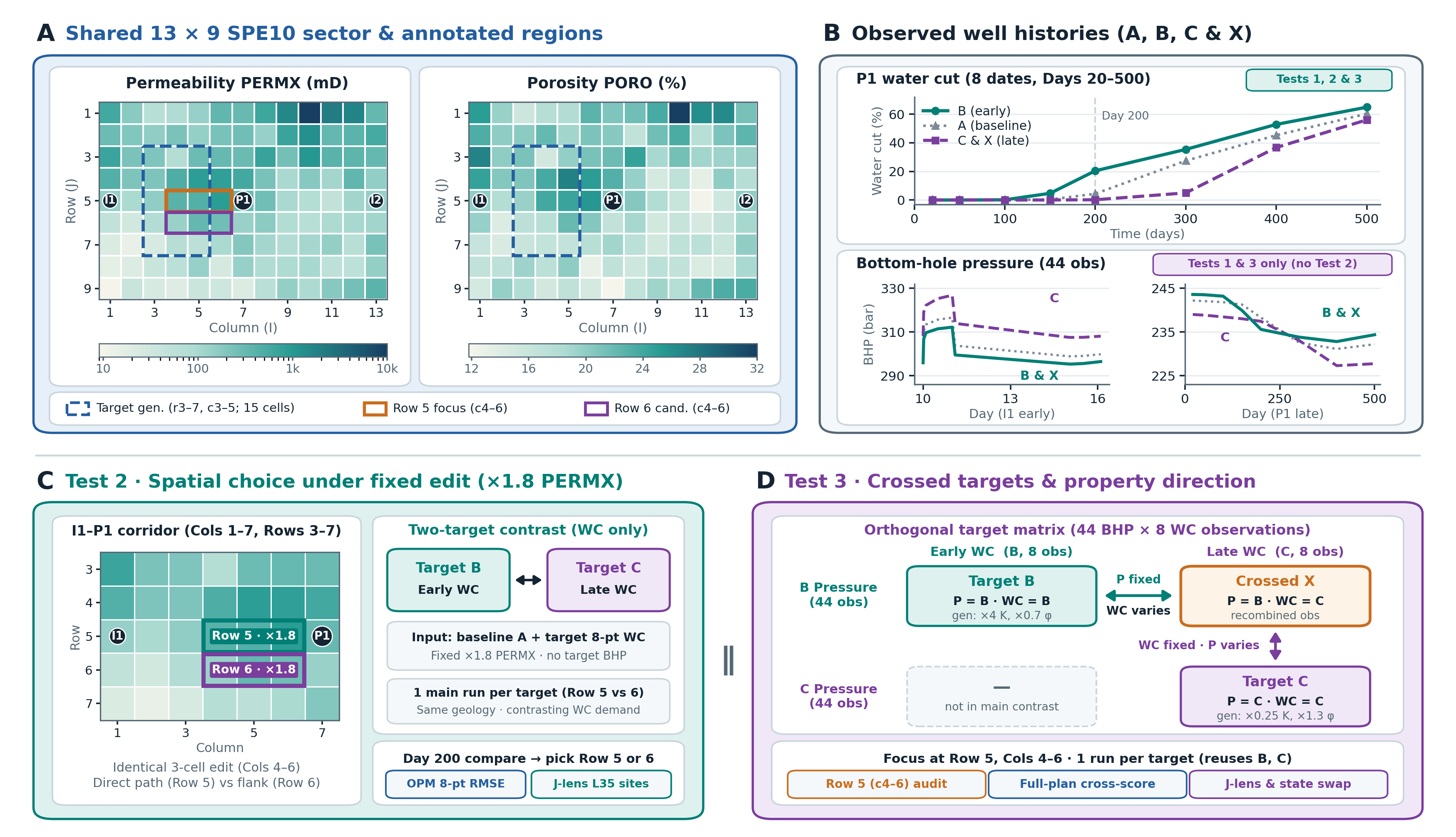}
\caption{Shared reservoir model, target well histories, and parallel experimental design. (A) Spatial distributions of PERMX and PORO, showing the 15-cell perturbation zone used offline to generate targets B and C (blue dashed box, Rows 3--7, Columns 3--5; undisclosed to the model), the I1--P1 study region at Row 5 (amber solid box, Columns 4--6), and the adjacent flank candidate at Row 6 in Test 2 (purple solid box, Columns 4--6). (B) Eight-date P1 water-cut series for baseline A and targets B, C, and X (shared by Tests 1--3; vertical dashed line marks day 200) and representative bottom-hole pressure histories (supplied only in Tests 1 and 3). (C) Zoomed I1--P1 corridor for Test 2 illustrating the Row 5 versus Row 6 choice under a fixed \ensuremath{\times}1.8 PERMX edit and water-cut-only B/C target contrast (one main run per target). (D) Orthogonal pressure \ensuremath{\times} water-cut matrix for Test 3 and the downstream evaluation workflow focused on Row 5, Columns 4--6.}
\label{fig2}
\end{figure}

All experiments use the same 13 \ensuremath{\times} 9 single-layer heterogeneous waterflooding sector extracted from SPE10~\citep{Christie2001} (grid-block dimensions 32 m \ensuremath{\times} 32 m \ensuremath{\times} 10 m; Fig.~\ref{fig2}A). Along Row 5 from left to right, the sector contains injection well I1 (Column 1), production well P1 (Column 7), and injection well I2 (Column 13) under fixed rate controls (100, 100, and 200 m\textsuperscript{3}/d for I1, I2, and P1, respectively, with one-day 140 m\textsuperscript{3}/d rate pulses applied to I1 on day 10 and I2 on day 15). Horizontal permeability (PERMX) and porosity (PORO) are supplied to the language model inside a plain-text DATA simulation deck. The unmodified OPM Flow~\citep{Rasmussen2021} simulation response defines baseline \textbf{A}. To construct contrasting target well histories, PERMX and PORO are inversely scaled across a 15-cell block between I1 and P1 spanning Rows 3--7 and Columns 3--5 (blue dashed box in Fig.~\ref{fig2}A), producing an early water-cut target (\textbf{B}) and a late water-cut target (\textbf{C}; Fig.~\ref{fig2}B and Table~\ref{tab1}). This blue dashed perturbation zone is used solely offline to synthesize target well histories; neither its location nor its scaling factors are disclosed to the language model.

Built on this shared reservoir and target set, Test 1 first establishes a physical baseline, after which Test 2 and Test 3 are conducted in parallel without exchanging model outputs across experiments; each condition uses a single greedy-decoded response (Fig.~\ref{fig1}B--D and Fig.~\ref{fig2}C--D):

\begin{itemize}\setlength{\itemsep}{3pt}\setlength{\parsep}{0pt}\setlength{\topsep}{3pt}

\item \textbf{Test 1 (unconstrained localization and physical sensitivity; Fig.~\ref{fig1}B and Fig.~\ref{fig2}A--B).} Provided with the complete bottom-hole pressure (44 observations) and P1 water-cut (8 observations) histories for A, B, and C, the language model freely selects the edited region, rock property, and scaling multiplier, with A testing whether the model leaves the deck unchanged when no mismatch exists. We then identify the local region jointly edited by the language model across its B and C proposals (Row 5, Columns 4--6; amber solid box in Fig.~\ref{fig2}A) and scan an identically shaped three-cell horizontal window across all 99 valid positions in the sector using \ensuremath{\times}1.8 permeability enhancement and \ensuremath{\times}0.5 reduction (198 OPM Flow simulations) to evaluate the physical sensitivity of well responses.

\item \textbf{Test 2 (spatial selection under a fixed edit; Fig.~\ref{fig2}A, top of Fig.~\ref{fig2}B, and Fig.~\ref{fig2}C).} Columns 4--6 and a \ensuremath{\times}1.8 PERMX enhancement are held fixed, restricting the model to choose between the direct interwell streamline at Row 5 (amber solid box in Fig.~\ref{fig2}A) and the adjacent flank at Row 6 (purple solid box in Fig.~\ref{fig2}A). Bottom-hole pressure data are omitted; only the P1 water-cut series (8 dates spanning days 20--500) for baseline A and the target scenario are supplied, testing early water cut (\textbf{B}) against late water cut (\textbf{C}). The model first compares the day-200 water-cut difference produced by enhancing Row 5 versus Row 6 and then selects the row yielding the smaller overall fit error, after which OPM Flow independently evaluates both candidate rows.

\item \textbf{Test 3 (property adjustment under orthogonal targets; Fig.~\ref{fig2}A, full Fig.~\ref{fig2}B, and Fig.~\ref{fig2}D).} Focusing on the fixed study region between I1 and P1 (Row 5, Columns 4--6; amber solid box in Fig.~\ref{fig2}A) under complete pressure and water-cut histories, we introduce a crossed target (\textbf{X}) combining the 44 pressure observations of B with the 8 water-cut observations of C (Table~\ref{tab1}). Comparing \textbf{B \ensuremath{\leftrightarrow} X} (pressure fixed, water cut varied) against \textbf{X \ensuremath{\leftrightarrow} C} (water cut fixed, pressure varied) separates pressure-driven and water-cut-driven demands. Across the B, X, and C proposals (with B and C reused from Test 1), we compare property choices and adjustment directions within this fixed region, perform local permeability enhancement/reduction audits, and cross-score the complete proposed plans against each target.

\end{itemize}

\begin{table}[H]
\centering
\caption{Construction of baseline and target well histories.}
\label{tab1}
\small
\renewcommand{\arraystretch}{1.16}
\setlength{\tabcolsep}{4pt}
\setlength{\manuscripttablewidth}{\dimexpr\linewidth-8\tabcolsep\relax}
\begin{tabular}{@{}L{0.218\manuscripttablewidth}C{0.166\manuscripttablewidth}C{0.154\manuscripttablewidth}C{0.233\manuscripttablewidth}C{0.229\manuscripttablewidth}@{}}
\toprule
\textbf{Well history} & \textbf{15-cell PERMX multiplier} & \textbf{15-cell PORO multiplier} & \textbf{Bottom-hole pressure (44 obs)} & \textbf{P1 water cut (8 obs)} \\
\midrule
A (baseline) & 1.00 & 1.00 & A & A \\
B (early water cut) & 4.00 & 0.70 & B & B \\
C (late water cut) & 0.25 & 1.30 & C & C \\
X (crossed target) & --- & --- & B & C \\
\bottomrule
\end{tabular}
\par\smallskip
\footnotesize\raggedright \textit{Note:} Multipliers apply relative to the original reservoir model inside the 15-cell blue dashed box in Fig.~\ref{fig2}A (Rows 3--7, Columns 3--5). Target X is a direct recombination of existing observation records and does not correspond to a separate geological simulation.\par
\end{table}

\subsection{\texorpdfstring{\raggedright}{}Language model and evaluation metrics}

All tasks are evaluated with the same locally hosted open-weight hybrid-architecture model, Qwen4-35B-A3B, executed in native BF16 weights with deep-thinking mode enabled and greedy decoding. Each prompt provides only the unmodified DATA deck, baseline simulation tables, and the current target table, with no figures, no target-generation parameters, and no simulator feedback or retry opportunity prior to submission.

Autonomous editing tasks (Tests 1 and 3) permit either leaving the reservoir model unchanged or submitting up to four rectangular grid-edit instructions specifying row and column bounds, rock property (PERMX or PORO), and a scaling multiplier; the spatial-selection task (Test 2) outputs only the selected row index. Every submitted edit is replayed independently in OPM Flow, and fit quality is reported separately using the 8-date P1 water-cut RMSE (days 20--500, in percentage points, pp) and the 44-point bottom-hole pressure RMSE (12 early dates across I1, I2, and P1 plus 8 late dates at P1, in bar).

\subsection{\texorpdfstring{\raggedright}{}Internal representation readouts and hidden-state swaps}

\textbf{Cross-layer J-lens readouts.} Using the Jacobian lens~\citep{Gurnee2026}, the residual hidden state \emph{h(L)} at each layer \emph{L} (layers 0--39) is transported into the final-layer basis via its fitted Jacobian matrix \emph{J(L)} and decoded through the model's RMSNorm and output head into vocabulary logits. For each token contrast, we record the score difference \ensuremath{\Delta}logit = logit(first word) \ensuremath{-} logit(second word) (positive values favoring the first word) and map it via the logistic function \emph{P} = \ensuremath{\sigma}(\ensuremath{\Delta}logit) onto an intuitive 0--100\% preference scale (50\% neutral, \ensuremath{>}50\% favoring the first word, \ensuremath{<}50\% favoring the second), aligned token by token along the model's own thinking text~\citep{Wang2026}. In Test 2, we scan the generated thinking trace for every mention of the adjacent rows (\emph{row 4}, \emph{row 5}, \emph{row 6}) and \emph{target}, extract the hidden state immediately following each mention before the next token is generated, and evaluate \emph{higher \ensuremath{-} lower} readouts (both per-mention mean \emph{P}(``higher'') at layer 35 and cross-layer \ensuremath{\Delta}logit curves), verified against \emph{stronger \ensuremath{-} weaker}, \emph{more \ensuremath{-} less}, and a control excluding mentions within \ensuremath{\pm}8 tokens of explicit comparative words. In Test 3, we apply the same two-stage protocol: prior to the first formal edit instruction, we scan every mention of injector \emph{I1} (\emph{high \ensuremath{-} low}) and \emph{water cut} (\emph{early \ensuremath{-} late}) across targets B, X, and C (with the same \ensuremath{\pm}8-token nearby-cue exclusion control), and during formal output we extract \emph{increase \ensuremath{-} decrease} readouts immediately prior to the first digit of each numerical multiplier inside PERMX and PORO edit instructions.

\textbf{Bidirectional pre-multiplier state swaps.} Three generation runs from Test 3 that edit Row 5, Columns 4--6 with opposite permeability adjustment directions (\ensuremath{\times}0.2, \ensuremath{\times}2.0, and \ensuremath{\times}0.5) are paired~\citep{Geiger2021}. Holding the recipient run's input prompt (geological deck and well-history tables) and generated thinking text fixed, hidden states from a run proposing the opposite direction are swapped in bidirectionally at layers 27, 31, 35, and 38 immediately after writing PERMX and before writing the first multiplier digit to test whether the output direction flips or reproduces the source multiplier. Full-state swaps are compared against J-lens readable-component swaps, preselected physical-word-pair swaps, and three equal-norm random-direction controls per condition (48 random controls in total).

\section{Results}

\subsection{\texorpdfstring{\raggedright}{}Test 1: Feedback-free spatial localization and full-sector sensitivity validation}

\begin{figure}[H]
\centering
\includegraphics[width=.96\linewidth]{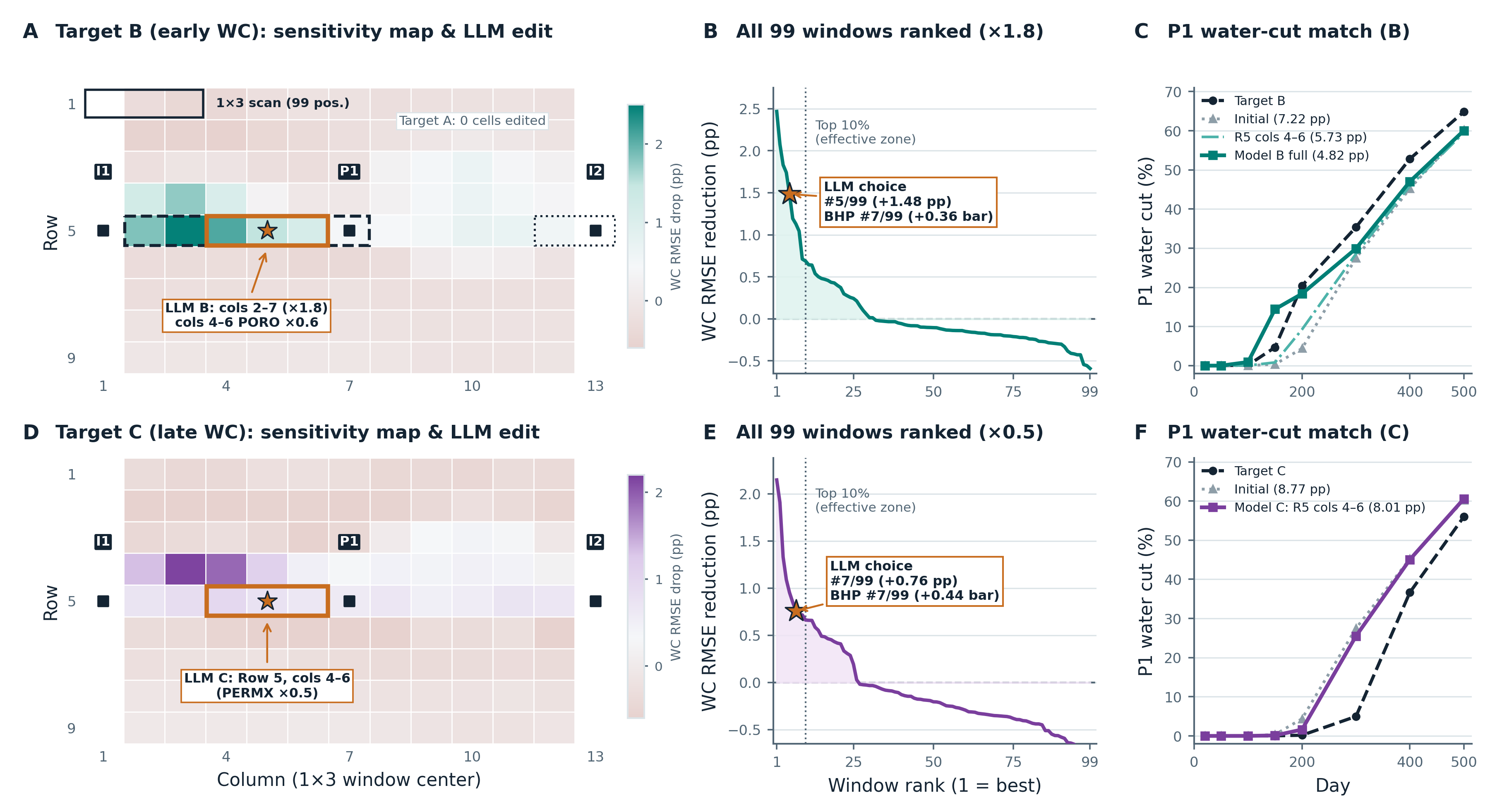}
\caption{Test 1: Full-sector 99-window sensitivity validation for targets B (top, A--C) and C (bottom, D--F). (A, D) Water-cut RMSE reduction heatmaps across all 99 horizontal 1 \ensuremath{\times} 3 windows in the 13 \ensuremath{\times} 9 sector, overlaid with the feedback-free edits proposed by Qwen4-35B-A3B (3B active parameters). (B, E) All 99 windows ranked from best to worst by water-cut RMSE reduction; the model's shared Row 5, Columns 4--6 selection ranks 5/99 under target B and 7/99 under target C (7/99 on bottom-hole pressure for both). (C, F) Independent OPM Flow P1 water-cut history-matching curves.}
\label{fig3}
\end{figure}

Without simulator feedback, the lightweight open-weight mixture-of-experts model Qwen4-35B-A3B (only 3B active parameters) reads the plain-text heterogeneous permeability field, baseline simulation tables, and target well histories directly, proposing distinct grid-editing plans across the three targets (Fig.~\ref{fig3}A, D). Under the zero-mismatch baseline \textbf{A}, the model correctly leaves the deck unmodified (0 cells edited). Under the early-water-cut target \textbf{B}, it enhances permeability along the I1--P1 main streamline at Row 5, Columns 2--7 (PERMX \ensuremath{\times}1.8), reduces porosity at Columns 4--6 (PORO \ensuremath{\times}0.6), and applies a minor adjustment near I2 at Columns 12--13 (PERMX \ensuremath{\times}0.9). Independent OPM Flow replay shows that this plan reduces the P1 water-cut RMSE from 7.22 pp to 4.82 pp, lifting day-200 water cut from 4.39\% to 18.37\% toward target B's 20.42\% (Fig.~\ref{fig3}C). Under the late-water-cut target \textbf{C}, the model focuses its edit on Row 5, Columns 4--6 (PERMX \ensuremath{\times}0.5), lowering the water-cut RMSE from 8.77 pp to 8.01 pp (day-200 water cut reduced from 4.39\% to 1.63\%) while reducing the 44-point bottom-hole pressure RMSE from 5.30 bar to 4.86 bar (Fig.~\ref{fig3}F and Table~\ref{tab2}).

To benchmark the model's localization against every comparable location in the reservoir, we sweep a 1 \ensuremath{\times} 3 horizontal window across all 99 valid positions of the 13 \ensuremath{\times} 9 grid (9 rows \ensuremath{\times} 11 starting columns), applying uniform PERMX \ensuremath{\times}1.8 under target B and PERMX \ensuremath{\times}0.5 under target C in independent OPM Flow runs (198 simulations in total). Fig.~\ref{fig3}A--B (target B) and Fig.~\ref{fig3}D--E (target C) present the full-sector sensitivity maps alongside the 99-window ranking curves. Under both targets, high-sensitivity regions concentrate tightly along the I1--P1 interwell streamline: over 80\% of sector locations yield negligible improvement or degrade the fit, and only the top \ensuremath{\sim}10\% appreciably reduce water-cut error. The shared three-cell zone selected autonomously by the model (Row 5, Columns 4--6) falls directly inside the peak-sensitivity core of both maps---alone lowering the water-cut RMSE by 1.48 pp under target B (rank 5/99 for water cut; 7/99 for bottom-hole pressure) and by 0.76 pp under target C (rank 7/99 for water cut; 7/99 for bottom-hole pressure). Unlike prior work relying on closed-source frontier models~\citep{Song2026Deck}, a compact open-weight model with only 3B active parameters accurately locates the dominant interwell flow corridor directly from text-based geological and production tables without trial-and-error simulator feedback.

Because Row 5 coincides with the high-permeability direct corridor connecting I1 and P1, however, unconstrained localization alone cannot exclude a simpler geometric shortcut: the model might merely select the highest-permeability row between the two wells rather than integrating spatial permeability structure with the target production response.

\subsection{\texorpdfstring{\raggedright}{}Test 2: Internal separation and composition of fixed permeability beliefs and opposing target judgments}

\begin{figure}[H]
\centering
\includegraphics[width=\linewidth]{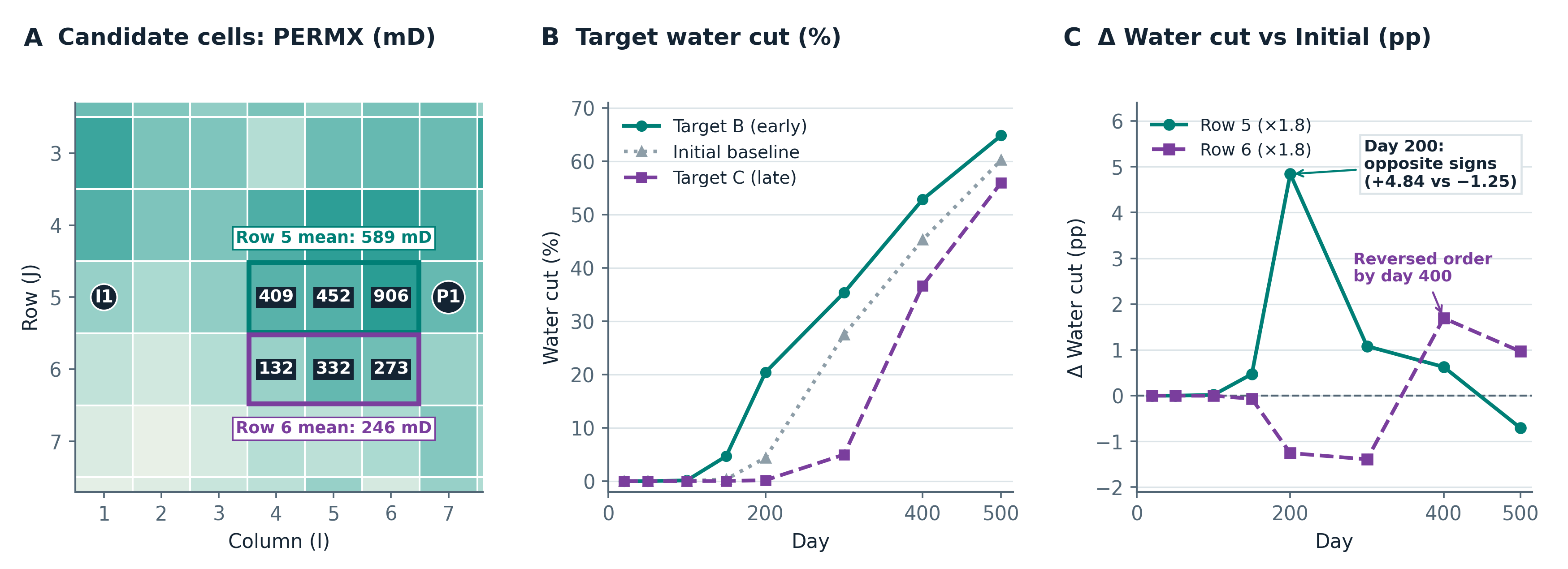}
\caption{Physical basis of Test 2: opposing early water-cut responses and late-time crossover induced by identical \ensuremath{\times}1.8 enhancement on adjacent rows. (A) Local PERMX field between I1 and P1 (Row 5 streamline mean 588.8 mD; Row 6 flank mean 245.5 mD). (B) P1 water-cut curves for early target B, baseline A, and late target C carried over from Test 1. (C) Water-cut change relative to baseline A after applying the identical PERMX \ensuremath{\times}1.8 edit to Row 5 versus Row 6.}
\label{fig4}
\end{figure}

To test the high-permeability shortcut hypothesis, Test 2 retains the same early-water-cut target \textbf{B} and late-water-cut target \textbf{C} from Test 1, but fixes the edit to Columns 4--6 with PERMX \ensuremath{\times}1.8 and restricts the model to choosing between two adjacent rows (Fig.~\ref{fig4}A--B): Row 5 along the I1--P1 main streamline (mean permeability 588.8 mD across Columns 4--6) versus Row 6 on the adjacent low-permeability flank (mean 245.5 mD). Independent OPM Flow simulations show that the identical permeability enhancement produces opposite early-breakthrough responses across these two rows (Fig.~\ref{fig4}C): enhancing Row 5 accelerates direct streamline advance, raising day-200 water cut from 4.39\% to 9.23\% (+4.84 pp), whereas enhancing Row 6 diverts part of the injected water into the flank, lowering day-200 water cut to 3.13\% (\ensuremath{-}1.25 pp) until flank breakthrough reverses the ordering after day 400. Evaluated over the full 8-date water-cut RMSE, Row 5 is superior for early-water-cut target \textbf{B} (5.73 vs. 7.52 pp), whereas Row 6 is superior for late-water-cut target \textbf{C} (8.56 vs. 9.59 pp). The language model matches the numerical simulator on both tasks---selecting high-permeability Row 5 for target B while deliberately bypassing the main streamline to select low-permeability Row 6 for target C---directly refuting a fixed high-permeability heuristic.

\begin{figure}[H]
\centering
\includegraphics[width=.94\linewidth]{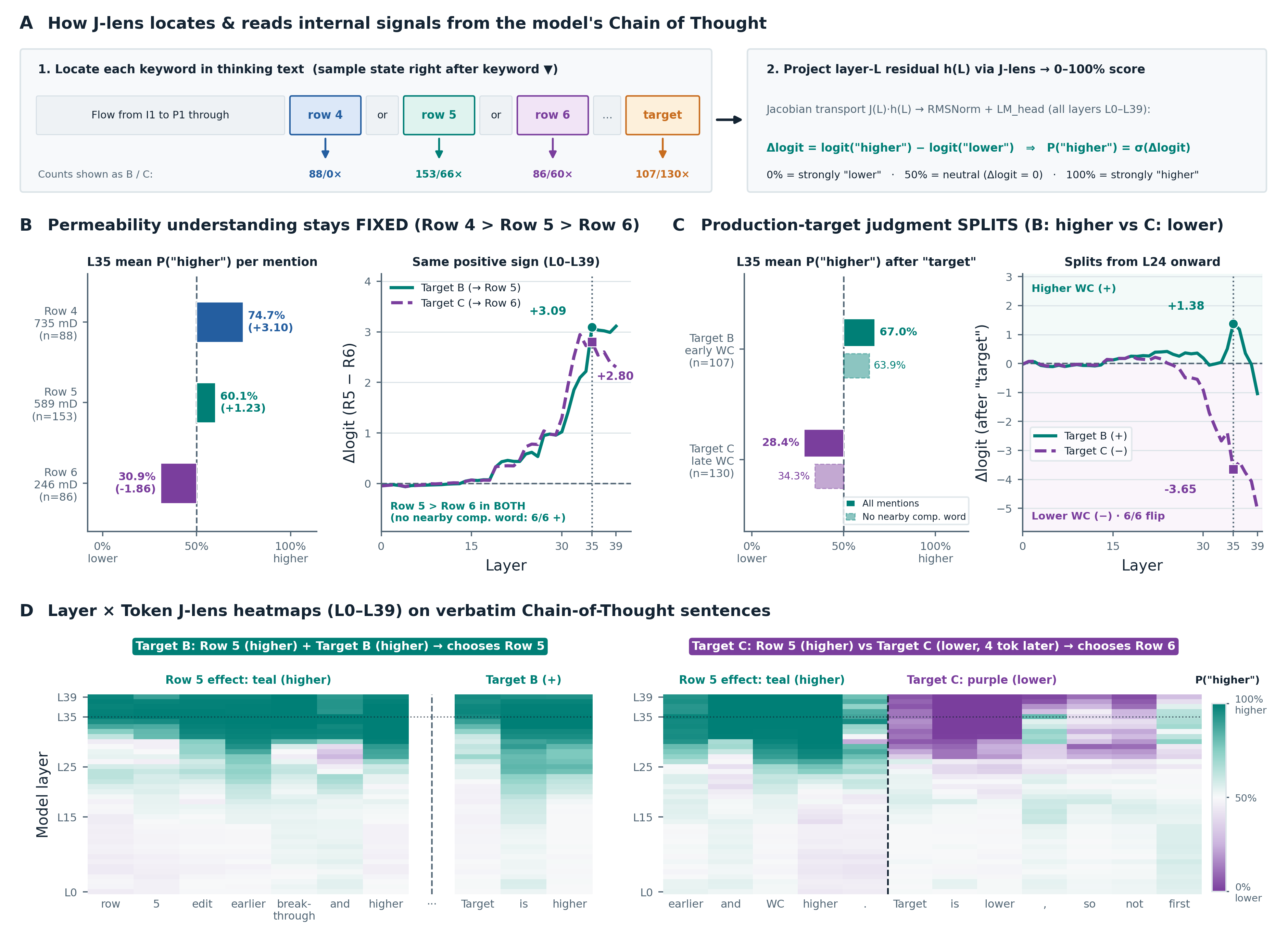}
\caption{Test 2 internal representations: J-lens localization protocol and the separation and composition of two signals. (A) Token-aligned readout protocol: every mention of row 4/5/6 and target in the model's thinking text is located (counts shown for B / C), and the immediately following hidden state h(L) is decoded into P(``higher''). (B) Invariant permeability beliefs: L35 per-mention mean P(``higher'') reproduces the true permeability ranking (left), while the Row 5 \ensuremath{-} Row 6 cross-layer curve stays strongly positive under both target B and target C (right). (C) Opposite target judgments: L35 mean after target flips across 50\% between target B (67.0\%) and target C (28.4\%) (left), diverging from L24 onward (right). (D) Forty-layer token-by-token heatmaps showing same-sign alignment under target B (selecting Row 5) versus a four-token sign conflict under target C (switching to Row 6).}
\label{fig5}
\end{figure}

To reveal why the model selects Row 5 for target B yet switches to Row 6 for target C on the exact same reservoir grid, we decode hidden states token by token along the model's generated thinking trace using J-lens (Fig.~\ref{fig5}A). At every occurrence of \emph{row 4}, \emph{row 5}, \emph{row 6}, or \emph{target}, we extract the immediately following hidden state \emph{h(L)} across layers 0--39 and map the \emph{higher \ensuremath{-} lower} score difference to a 0--100\% preference scale \emph{P}(``higher'') = \ensuremath{\sigma}(\ensuremath{\Delta}logit). The readouts show that the model internally separates an invariant representation of static permeability from a target-dependent judgment of desired production response, and combines the two along the thinking trace to reach opposite choices (Fig.~\ref{fig5}B--D):

\begin{enumerate}\setlength{\itemsep}{3pt}\setlength{\parsep}{0pt}\setlength{\topsep}{3pt}

\item \textbf{Static permeability beliefs remain invariant (Fig.~\ref{fig5}B).} Whenever the model mentions the three adjacent rows, per-mention mean layer-35 readouts faithfully reproduce the true rock permeability ordering: \textbf{Row 4} (735 mD, 74.7\%, mean \ensuremath{\Delta}logit = +3.10) \ensuremath{>} \textbf{Row 5} (589 mD, 60.1\%, +1.23) \ensuremath{>} \textbf{Row 6} (246 mD, 30.9\%, \ensuremath{-}1.86). Tracking the Row 5 \ensuremath{-} Row 6 difference across all 40 layers, both runs remain strongly positive from layer 19 onward regardless of whether the model ultimately chooses Row 5 (target B, +3.09 at L35) or Row 6 (target C, +2.80 at L35), showing a stable physical judgment that Row 5 is more permeable and drives faster breakthrough.

\item \textbf{Target production judgments flip cleanly in opposite directions (Fig.~\ref{fig5}C).} In contrast, at mentions of \emph{target}, the exact same probe diverges into opposite directions starting at layer 24: favoring ``higher'' under target B (L35 per-mention mean 67.0\%, \ensuremath{\Delta}logit = +1.38) and ``lower'' under target C (28.4\%, \ensuremath{-}3.65). This reversal persists after excluding all mentions within \ensuremath{\pm}8 tokens of explicit comparative words (63.9\% for target B vs. 34.3\% for target C) and holds across all three synonym pairs (6/6 positive Row 5 \ensuremath{-} Row 6 contrasts; 6/6 zero-crossing target reversals).

\item \textbf{The two signals compose into opposite decisions along the thinking trace (Fig.~\ref{fig5}D).} Forty-layer token-by-token heatmaps visualize this composition directly. Under target B, evaluating Row 5's effect (teal) aligns with the target judgment (teal), leading to Row 5. Under target C, immediately after judging that Row 5 raises water cut (teal), shifting just four tokens later to \emph{Target is lower} flips layers 25--39 cleanly to purple (favoring ``lower''); facing this direct conflict, the model rules out Row 5 and selects Row 6.

\end{enumerate}

Test 2 clarifies how spatial permeability beliefs and dynamic target demands combine to choose a flow path under a single water-cut constraint. In practical history matching, however, engineers must simultaneously reconcile coupled \textbf{bottom-hole pressure} and \textbf{water-cut} observations within the \textbf{same region}, balancing permeability (PERMX, governing flow conductance) against porosity (PORO, governing storage volume). This raises two deeper questions: first, under composite well histories, can the model internally decouple pressure and water-cut observations and map them onto PERMX and PORO without cross-talk? Second, do these decoded internal states merely correlate with generated text, or do they exert genuine causal control over the final numerical multipliers?

\subsection{\texorpdfstring{\raggedright}{}Test 3: Internal decoupling of pressure--PERMX and water-cut--PORO channels and causal validation}

\begin{figure}[H]
\centering
\includegraphics[width=.90\linewidth]{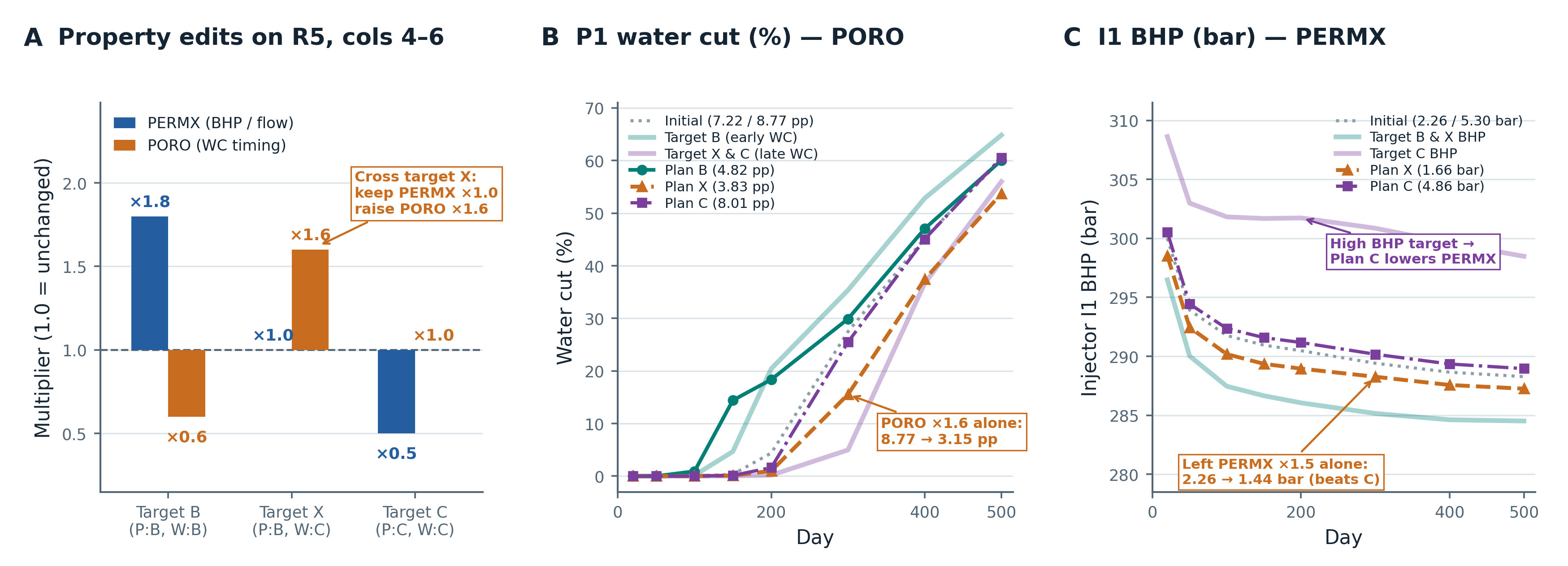}
\caption{Physical basis of Test 3: rock-property choices under crossed well histories and the PORO--water-cut versus PERMX--pressure division of labor. (A) Proposed PERMX and PORO multipliers on the shared three-cell zone (Row 5, Columns 4--6), where crossed target X keeps PERMX at \ensuremath{\times}1.0 while increasing PORO to \ensuremath{\times}1.6. (B) P1 water-cut curves showing that PORO \ensuremath{\times}1.6 alone cuts target X's error from 8.77 to 3.15 pp (full plan X: 3.83 pp). (C) Injector I1 bottom-hole pressure curves showing that near-injector PERMX \ensuremath{\times}1.5 alone cuts pressure error from 2.26 to 1.44 bar, enabling full plan X (1.66 bar) to separate low-pressure target X from high-pressure target C (plan C: 4.86 bar) under identical late water cut.}
\label{fig6}
\end{figure}

To answer both questions, Test 3 focuses on the shared I1--P1 three-cell zone identified across Tests 1 and 2 (Row 5, Columns 4--6) and adds a \textbf{crossed target X} alongside targets \textbf{B} and \textbf{C}, pairing all 44 bottom-hole pressure observations of B with the 8 late-water-cut observations of C to orthogonalize pressure and water-cut constraints in the prompt. Across B, X, and C, the model assigns three distinct rock-property combinations to the exact same three cells (Fig.~\ref{fig6}A). For early-water-cut, low-pressure-drop target \textbf{B}, it raises permeability and reduces porosity (PERMX \ensuremath{\times}1.8, PORO \ensuremath{\times}0.6). For late-water-cut, high-pressure-drop target \textbf{C}, it lowers permeability while preserving porosity (PERMX \ensuremath{\times}0.5, PORO \ensuremath{\times}1.0). For \textbf{crossed target X}---requiring B's low pressure drop alongside C's late breakthrough---the model \textbf{holds permeability unchanged across these three cells (PERMX \ensuremath{\times}1.0)} and markedly increases porosity (PORO \ensuremath{\times}1.6), complemented by near-injector enhancement at Columns 2--3 (PERMX \ensuremath{\times}1.5) and a minor right-side adjustment at Columns 9--11 (PERMX \ensuremath{\times}0.8). Independent OPM Flow replay and single-edit ablations confirm this physical division of labor between porosity-controlled water cut and permeability-controlled pressure (Fig.~\ref{fig6}B--C and Table~\ref{tab2}). On water cut (Fig.~\ref{fig6}B), PORO \ensuremath{\times}1.6 alone lowers target X's RMSE from 8.77 pp to 3.15 pp while leaving pressure error nearly unchanged (2.44 bar). On injector I1 bottom-hole pressure (Fig.~\ref{fig6}C), near-injector PERMX \ensuremath{\times}1.5 alone lowers pressure RMSE from 2.26 bar to 1.44 bar (though alone it worsens water cut to 9.40 pp). Combining the two property adjustments yields simultaneous improvement on both metrics under target X (3.83 pp water cut and 1.66 bar pressure), cleanly separating low-pressure target X from high-pressure target C (plan C lowers pressure error to 4.86 bar) despite identical water-cut histories. The full cross-evaluation matrix in Table~\ref{tab2} further confirms that transferring any plan to a mismatched target substantially increases error.

\begin{table}[H]
\centering
\caption{Independent OPM Flow error matrix across all three complete proposals and targets (P1 water-cut RMSE / 44-point bottom-hole pressure RMSE).}
\label{tab2}
\small
\renewcommand{\arraystretch}{1.16}
\setlength{\tabcolsep}{4pt}
\setlength{\manuscripttablewidth}{\dimexpr\linewidth-10\tabcolsep\relax}
\begin{tabular}{@{}L{0.17\manuscripttablewidth}C{0.185\manuscripttablewidth}C{0.16\manuscripttablewidth}C{0.16\manuscripttablewidth}C{0.16\manuscripttablewidth}C{0.165\manuscripttablewidth}@{}}
\toprule
\textbf{Evaluation target} & \textbf{Pressure / water-cut source} & \textbf{Baseline model} & \textbf{Plan B} & \textbf{Plan X} & \textbf{Plan C} \\
\midrule
B (early water cut) & P: B / WC: B & 7.22~pp /\newline 2.26~bar & \textbf{4.82~pp /\newline 4.62~bar} & 12.00~pp /\newline 1.66~bar & 8.29~pp /\newline 2.75~bar \\
X (crossed target) & P: B / WC: C & 8.77~pp /\newline 2.26~bar & 12.67~pp /\newline 4.62~bar & \textbf{3.83~pp /\newline 1.66~bar} & 8.01~pp /\newline 2.75~bar \\
C (late water cut) & P: C / WC: C & 8.77~pp /\newline 5.30~bar & 12.67~pp /\newline 6.72~bar & 3.83~pp /\newline 6.13~bar & \textbf{8.01~pp /\newline 4.86~bar} \\
\bottomrule
\end{tabular}
\par\smallskip
\footnotesize\raggedright \textit{Note:} Bold values highlight the best-performing matched proposal on each target's governing metric(s). Transferring any proposal to a mismatched target degrades fit quality.\par
\end{table}

\begin{figure}[H]
\centering
\includegraphics[width=\linewidth]{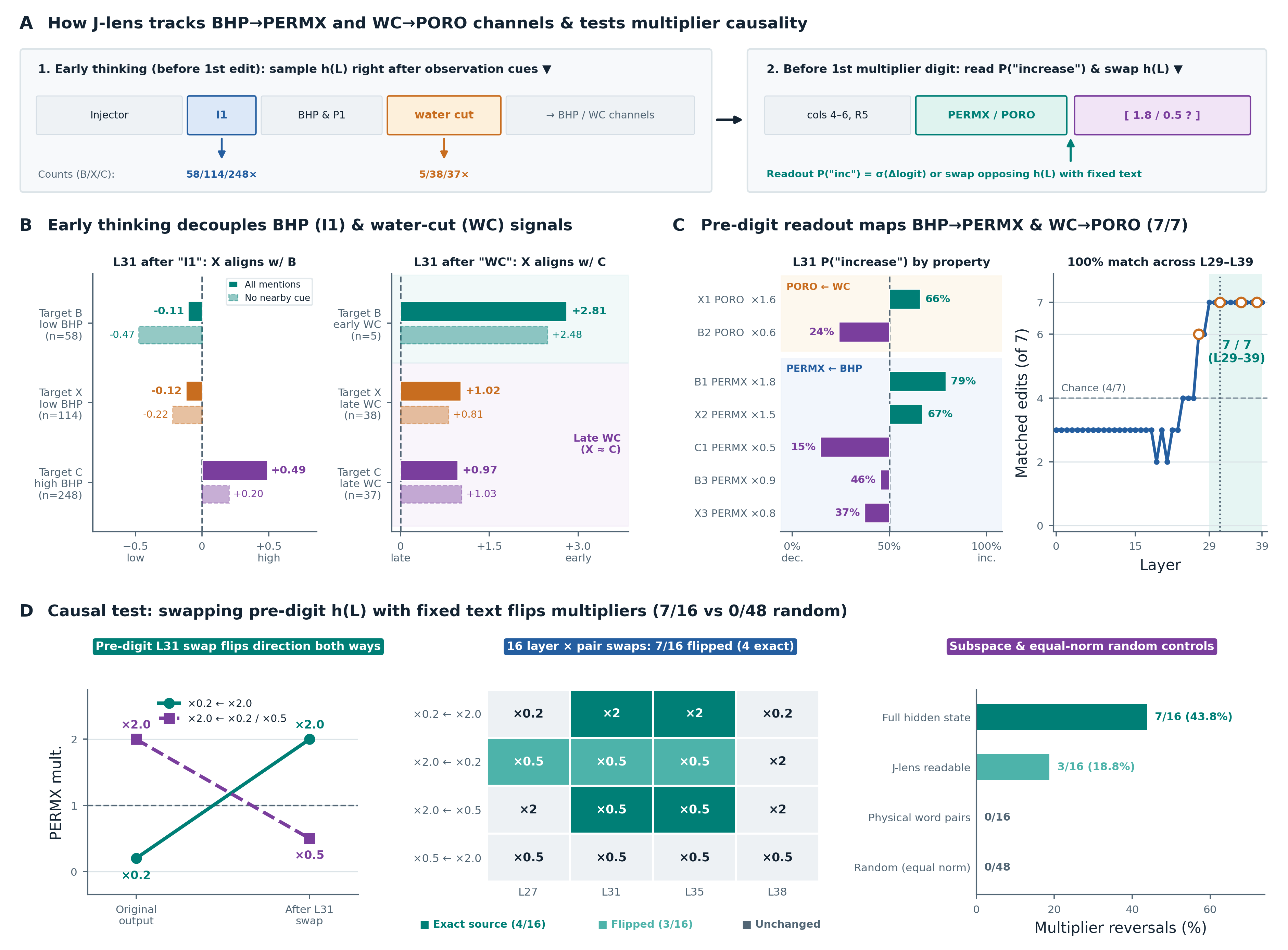}
\caption{Test 3 internal mechanisms: orthogonal pressure--PERMX and water-cut--PORO decoupling and causal validation. (A) Two-stage readout and swap protocol mirroring Fig.~\ref{fig5}A: scanning I1 and water cut mentions in early thinking across B, X, and C (B), followed by pre-digit J-lens readouts (C) and hidden-state swaps (D) immediately after writing PERMX or PORO. (B) Early decoupling of observations at L31 (solid bars: all mentions; dashed light bars: excluding \ensuremath{\pm}8-token nearby cue words): I1 groups by pressure (X \ensuremath{\approx} B, below C) whereas water cut groups by breakthrough timing (X \ensuremath{\approx} C, below B). (C) Pre-digit L31 P(``increase'') grouped by PORO \ensuremath{\leftarrow} WC and PERMX \ensuremath{\leftarrow} BHP (left) and cross-layer directional match count across L0--L39, reaching 7/7 continuously over L29--L39 (right). (D) Bidirectional causal state swaps with fixed input prompt and thinking text: L31 flip trajectories (left), 16-condition swap matrix yielding 7/16 reversals and 4/16 exact source reproductions (middle), and comparison against J-lens readable subspace (3/16), physical word pairs (0/16), and 48 equal-norm random controls (0/48) (right).}
\label{fig7}
\end{figure}

To trace how the pressure \ensuremath{\rightarrow} PERMX and water-cut \ensuremath{\rightarrow} PORO pathways progress internally from early observation diagnosis to executable numerical multipliers, we perform two-stage hidden-state readouts and causal swaps along the reasoning timeline (Fig.~\ref{fig7}A):

\begin{enumerate}\setlength{\itemsep}{3pt}\setlength{\parsep}{0pt}\setlength{\topsep}{3pt}

\item \textbf{Early thinking decouples pressure and water-cut observations into orthogonal internal signals (Fig.~\ref{fig7}B).} Before the first edit instruction is written, we locate every mention of injector \emph{I1} and \emph{water cut} across targets B, X, and C and read layer-31 J-lens scores immediately after each mention. Crossed target \textbf{X} (orange bars) switches group membership cleanly between the two observation cues. After \emph{I1}, the \emph{high \ensuremath{-} low} readout groups strictly by \textbf{pressure target}, with low-pressure targets \textbf{B (\ensuremath{-}0.11)} and \textbf{X (\ensuremath{-}0.12)} nearly overlapping and well below high-pressure target \textbf{C (+0.49)}. After \emph{water cut}, the \emph{early \ensuremath{-} late} readout groups strictly by \textbf{water-cut target}, with late-breakthrough targets \textbf{X (+1.02)} and \textbf{C (+0.97)} nearly overlapping and well below early-breakthrough target \textbf{B (+2.81)}. Excluding all mentions within \ensuremath{\pm}8 tokens of explicit cue words (dashed light bars in Fig.~\ref{fig7}B) leaves both orthogonal groupings intact (\emph{I1}: B \ensuremath{-}0.47, X \ensuremath{-}0.22 vs. C +0.20; \emph{water cut}: B +2.48 vs. X +0.81, C +1.03).

\item \textbf{Before the first multiplier digit is written, the two channels converge onto property-specific adjustment directions (Fig.~\ref{fig7}C).} Extracting \emph{h(L)} right after the model writes the property name (PORO or PERMX) and prior to writing the first numerical digit, decoded \emph{P}(``increase'') values separate cleanly by property channel. Along the \textbf{PORO \ensuremath{\leftarrow} water cut} channel, the late-water-cut porosity increase (X1 PORO \ensuremath{\times}1.6) already reads \textbf{66\%} toward increase at L31, whereas the early-water-cut porosity reduction (B2 PORO \ensuremath{\times}0.6) flips to \textbf{24\%}. Along the \textbf{PERMX \ensuremath{\leftarrow} pressure/conductance} channel, low-pressure left-side enhancements (B1 \ensuremath{\times}1.8 at \textbf{79\%}; X2 \ensuremath{\times}1.5 at \textbf{67\%}) strongly favor increase, while high-pressure interwell reduction (C1 \ensuremath{\times}0.5 at \textbf{15\%}) and right-side trims (B3 at 46\%; X3 at 37\%) all favor decrease. Across all 40 layers, all \textbf{7/7} formal edit instructions across B, X, and C achieve \textbf{100\% directional agreement} continuously from layer 29 through layer 39 (11 consecutive layers).

\item \textbf{Pre-multiplier hidden states exert direct causal control over the emitted numerical multiplier (Fig.~\ref{fig7}D).} While the first two stages establish observational decoupling and pre-digit directional encoding, they remain correlational. To test whether these pre-multiplier states causally drive the final output, we pair three PERMX-editing runs that modify the same three cells (Row 5, Columns 4--6) in opposite directions (\ensuremath{\times}2.0 under early low-pressure target B, an early misdiagnosed \ensuremath{\times}0.2 case, and \ensuremath{\times}0.5 under late high-pressure target C). Keeping the input prompt (geological deck and well-history tables) and all previously generated thinking text strictly unchanged, we replace the recipient run's hidden state \emph{h(L)} with that from a run proposing the opposite direction immediately after writing PERMX and before the first multiplier digit across four layers (L27, L31, L35, L38; 16 bidirectional swaps in total).\par\newpage \textbf{7/16 swaps (43.8\%)} reverse the emitted multiplier direction, including \textbf{4 exact reproductions of the source multiplier}---for instance, at L31, transplanting the \ensuremath{\times}2.0 hidden state into the \ensuremath{\times}0.2 run flips its output to \textbf{\ensuremath{\times}2.0}, while transplanting the \ensuremath{\times}0.2 or \ensuremath{\times}0.5 state into the \ensuremath{\times}2.0 run flips its output to \textbf{\ensuremath{\times}0.5}. Replacing only the J-lens readable subspace still induces \textbf{3/16 (18.8\%)} reversals, whereas \textbf{48 equal-norm random-direction perturbations} at the exact same positions produce \textbf{0/48} reversals. These controls rule out random perturbation or surface-text artifacts and confirm that the converged pre-multiplier state directly and bidirectionally controls the final rock-property multiplier.

\end{enumerate}

\begingroup\ClosingSectionSpacing

\clearpage
\section{Discussion}

\subsection{\texorpdfstring{\raggedright}{}A dual-pathway framework linking subsurface heterogeneity and production dynamics}

The model's decisions in feedback-free history matching do not rely on isolated empirical rules; instead, they follow a dual-pathway reasoning mechanism driven jointly by \textbf{geological understanding} and \textbf{dynamic target demands} (Fig.~\ref{fig8}). The left pathway operates on permeability, porosity, and well geometry to answer what flow response a local perturbation will produce. The right pathway operates on bottom-hole pressure, water cut, and response timing to answer what flow change the target well history requires. Kept functionally separate inside the model, the two pathways converge into integrated physical reasoning and branch into two concrete engineering decisions: choosing which flow pathway to modify when edit magnitude is fixed (Test 2), and choosing which rock property and adjustment sign to apply when edit location is fixed (Test 3).

This framework explains why the model avoids rigid geometric or lexical shortcuts on a fixed heterogeneous reservoir. Physically, the static heterogeneity structure sets the relative flow roles of competing corridors and rock properties, so that internal evaluation should remain invariant when the geological deck is unchanged; what determines the final edit direction is the production target entering from the right pathway. When the breakthrough target reverses or when pressure and water-cut constraints are recombined, the model does not distort its assessment of the underlying rock; it simply re-matches expected flow consequences against required well changes during integrated judgment to yield opposite spatial locations or distinct permeability--porosity combinations. Mechanistically, token-aligned internal readouts expose the independent encoding of geological evaluations and multi-source observations along the reasoning trace~\citep{Gurnee2026,Wang2026}, while pre-multiplier hidden-state swaps confirm that the converged internal state directly and causally drives the final parameter direction~\citep{Geiger2021}.

\begin{figure}[H]
\centering
\includegraphics[width=\linewidth]{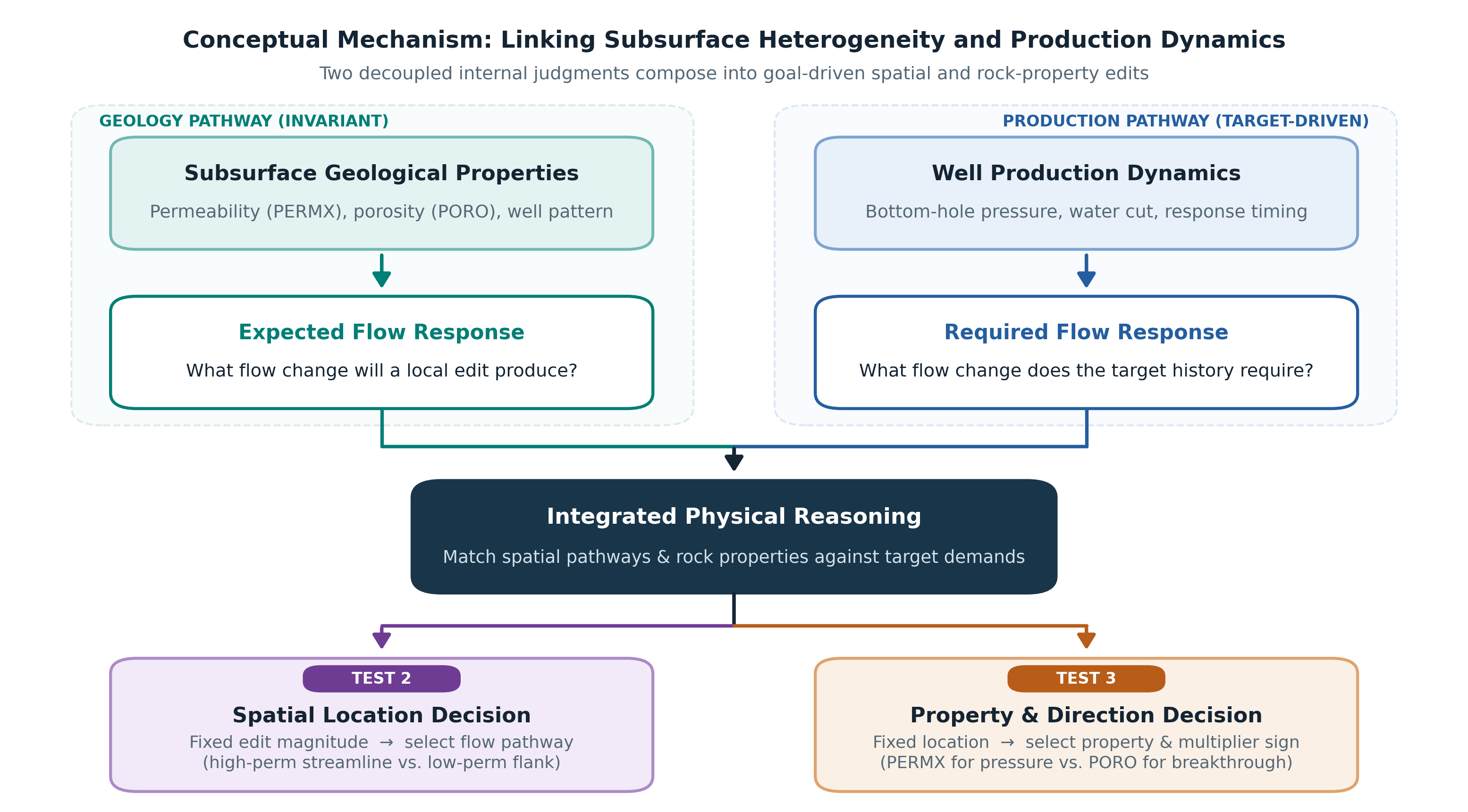}
\caption{Conceptual dual-pathway physical reasoning framework linking subsurface geological properties and well production dynamics. Inside the model, an invariant geology pathway encoding expected flow responses (left) is kept separate from a target-driven production pathway encoding required flow responses (right); their integration branches into spatial location decisions (Test 2) and rock-property and multiplier-direction decisions (Test 3).}
\label{fig8}
\end{figure}

\subsection{\texorpdfstring{\raggedright}{}Implications for subsurface model programming, development design, and post-training}

For the practical deployment and continued evolution of \emph{Subsurface Model Programming}~\citep{Song2026Deck}, these mechanistic findings carry three implications:

\begin{enumerate}\setlength{\itemsep}{3pt}\setlength{\parsep}{0pt}\setlength{\topsep}{3pt}

\item \textbf{Local deployment potential of compact open-weight models.} With only 3B active parameters and no simulator interaction, an open-weight model identifies the dominant interwell flow corridor and separates the physical roles of PERMX and PORO. Spatial--dynamic physical priors are therefore not exclusive to frontier closed-weight models, pointing toward viable on-premise deployment in data-sensitive, compute-constrained field environments.

\item \textbf{Extension from history matching to field development design.} Although history matching provides a controlled testbed here, the internal reasoning structure linking spatial heterogeneity, flow pathways, and pressure or breakthrough responses shares the same physical core as reservoir development design---including well placement, injection--production pattern optimization, completion interval selection, and water-control strategy. History matching fixes the well pattern to invert subsurface properties, whereas development design fixes the geological model to choose engineering interventions. Consequently, within a collaborative loop pairing qualitative physical hypotheses from a language model with quantitative simulator verification, compact models possess the mechanistic foundation not only for history-matching initialization but also for preliminary development planning.

\item \textbf{Physics-consistent post-training for open-weight reservoir models.} Current fine-tuning and reinforcement learning for domain language models typically reward only final fit error or objective improvement, which can incentivize superficial textual heuristics. Following representation-aware fine-tuning approaches~\citep{Buehler2026}, the criteria verified here---invariant static geological representations paired with target-synchronized flips in dynamic and property-direction representations---can be formulated as offline diagnostic metrics or auxiliary reward signals during post-training, strengthening internal physical consistency before deployment rather than rewarding answers that happen to be right.

\end{enumerate}

\subsection{\texorpdfstring{\raggedright}{}Limitations and future work}

Several boundaries qualify the present conclusions and define priorities for future work:

\begin{enumerate}\setlength{\itemsep}{3pt}\setlength{\parsep}{0pt}\setlength{\topsep}{3pt}

\item \textbf{Reservoir dimensionality and operational complexity.} To cleanly isolate spatial pathways, single-variable observations, and causal interventions, all experiments use a two-dimensional, single-layer 13 \ensuremath{\times} 9 SPE10 two-phase waterflood under fixed injection and production rates. Representation behavior under three-dimensional multilayer crossflow, fault compartmentalization, bottom-hole-pressure control, and geological uncertainty remains to be tested.

\item \textbf{Quantitative accuracy ceiling of feedback-free single-turn editing.} Without simulator feedback, the compact open-weight model reliably determines edit location, rock property, and adjustment sign, whereas exact numerical multipliers remain semi-quantitative (improving one metric can occasionally trade off against another). Coupling the model with numerical simulation remains necessary for quantitative convergence.

\item \textbf{Depth of circuit-level characterization.} J-lens provides a linear readout projected onto vocabulary directions, and causal state swaps focus on the terminal decision point immediately before multiplier generation. Combining cross-layer ablations with sparse feature decomposition will be needed to map the full mid-layer computation that converts raw grid arrays and well-history tables into spatial flow representations.

\end{enumerate}

\clearpage
\section{Conclusion}

Using a heterogeneous SPE10 waterflood benchmark, this study investigated how a compact open-weight language model (Qwen4-35B-A3B, 3B active parameters) connects subsurface spatial properties to well production dynamics through three linked tests---unconstrained localization, fixed-magnitude pathway reversal, and orthogonal pressure--water-cut decoupling with causal state swapping. Three main findings emerge:

\begin{enumerate}\setlength{\itemsep}{3pt}\setlength{\parsep}{0pt}\setlength{\topsep}{3pt}

\item \textbf{Feedback-free localization of the dominant flow corridor.} Given only plain-text grid arrays and well-history tables, the 3B-active-parameter model makes no unnecessary edits when simulated and observed histories agree, and autonomously selects the I1--P1 streamline core under both early- and late-water-cut targets---ranking within the top 5\%--7\% of all 99 comparable windows across the sector (5/99 and 7/99 for water cut; 7/99 for bottom-hole pressure on both targets).

\item \textbf{Separation and composition of invariant heterogeneity beliefs and target demands.} Under a fixed permeability enhancement, the model selects the high-permeability streamline for early breakthrough and the adjacent low-permeability flank for late breakthrough. Token-aligned J-lens readouts confirm that internal permeability ranking remains invariant while target production judgments flip across tasks, composing in real time along the thinking trace into opposite location choices.

\item \textbf{Orthogonal decoupling of multi-source observations and causal control over property multipliers.} Under crossed pressure and water-cut histories, the model separates injector pressure and producer water-cut observations into non-interfering internal representations during early thinking, and converges onto 100\% (7/7) directionally accurate PERMX and PORO encodings before writing the first multiplier digit. Holding the input prompt (reservoir grid and well histories) and all generated thinking text strictly unchanged, replacing the pre-digit hidden state with that from a run proposing the opposite permeability change reverses the emitted multiplier in 7/16 bidirectional trials (including 4 exact reproductions of the source multiplier), whereas 48 equal-norm random perturbations produce zero reversals (0/48)---establishing direct causal control of internal states over final engineering multipliers.

\end{enumerate}

Taken together, these findings move beyond black-box evaluations that judge language models solely by final history-matching scores. They demonstrate for the first time in subsurface reservoir modeling that a compact open-weight language model does not merely assemble answers from memorized text or fixed heuristics, but spontaneously organizes a separable, observable, and causally effective dual-pathway physical reasoning structure linking geological understanding to dynamic well demands. This establishes a mechanistic foundation both for history matching within \emph{Subsurface Model Programming} and for autonomous well-placement and field development design, pointing toward a next generation of human--AI reservoir modeling workflows in which internal physical reasoning can be verified, audited, and systematically reinforced through counterfactual physics consistency.

\par\endgroup
\clearpage
\raggedright
\renewcommand{\refname}{References and notes}
\bibliographystyle{unsrtnat}
\bibliography{references}
\end{document}